\documentclass[aps,prx,twocolumn,nopacs,superscriptaddress]{revtex4-2}
\usepackage[utf8]{inputenc}
\usepackage[T1]{fontenc}

\usepackage{graphicx}  
\usepackage{dcolumn}   
\usepackage{bm}        
\usepackage{amssymb}   
\usepackage{amsmath}
\usepackage{units}
\usepackage[english]{babel}
\usepackage[dvipsnames]{xcolor}
\usepackage{xfrac}
\usepackage{multirow}
\usepackage{stackrel}
\usepackage{appendix}
\usepackage{float}

\usepackage[%
colorlinks=true,
urlcolor=RoyalBlue,
linkcolor=RoyalBlue,
citecolor=RoyalBlue,
]{hyperref}
\usepackage{vmargin}
\setpapersize{A4} \oddsidemargin20mm \textwidth170mm \topmargin10mm
\usepackage{sidecap}
\sidecaptionvpos{figure}{t} 

\usepackage[type1]{libertine}
\usepackage{textcomp}
\usepackage[scaled=.85]{beramono}
\usepackage[libertine,cmintegrals,cmbraces,vvarbb,slantedGreek]{newtxmath}
\usepackage[scr=boondoxo]{mathalfa}
\usepackage{bm}
\usepackage[lf]{carlito}

\usepackage{braket}
\usepackage{bm}

\makeatletter
\DeclareRobustCommand{\cev}[1]{%
  \mathpalette\do@cev{#1}%
}
\newcommand{\do@cev}[2]{%
  \fix@cev{#1}{+}%
  \reflectbox{$\m@th#1\vec{\reflectbox{$\fix@cev{#1}{-}\m@th#1#2\fix@cev{#1}{+}$}}$}%
  \fix@cev{#1}{-}%
}
\newcommand{\fix@cev}[2]{%
  \ifx#1\displaystyle
    \mkern#21mu
  \else
    \ifx#1\textstyle
      \mkern#21mu
    \else
      \ifx#1\scriptstyle
        \mkern#20mu
      \else
        \mkern#20mu
      \fi
    \fi
  \fi
}
\makeatother

\newcommand{\panelcaption}[1]{(#1)}

\newcommand{\nocontentsline}[3]{}
\newcommand{\tocless}[2]{\bgroup\let\addcontentsline=\nocontentsline#1{#2}\egroup}

\newcommand{\Dz}{\Delta_0}
\newcommand{\K}{K}                 
\newcommand{\Dc}{\mathcal{D}}
\newcommand{\Om}{\Omega}
\newcommand{\IJSR}{I_{\mathrm{JSR}}}

\begin{document}

\title{Josephson Spin Resonance: dc Detection of Single-Spin Coherence Driven by the ac Josephson Effect}

\author{Tom\'as M. Sintes-Pineda}
\affiliation{Departamento de F\'{i}sica Te\'{o}rica de la Materia Condensada, Universidad Aut\'{o}noma de Madrid, 28049 Madrid, Spain}
\affiliation{Condensed Matter Physics Center (IFIMAC), Universidad Aut\'{o}noma de Madrid, 28049 Madrid, Spain}

\author{Christian R. Ast}
\affiliation{Max-Planck-Institut f\"ur Festk\"orperforschung, Heisenbergstra{\ss}e 1, 70569 Stuttgart, Germany}

\author{Juan Carlos Cuevas}
\affiliation{Departamento de F\'{i}sica Te\'{o}rica de la Materia Condensada, Universidad Aut\'{o}noma de Madrid, 28049 Madrid, Spain}
\affiliation{Condensed Matter Physics Center (IFIMAC), Universidad Aut\'{o}noma de Madrid, 28049 Madrid, Spain}
\email{juancarlos.cuevas@uam.es}

\date{\today}

\begin{abstract}
A superconducting tunnel junction subject to a bias voltage $V$ generates an ac field of frequency $\omega_{\rm J} = 2eV/\hbar$,
the ac Josephson effect. Here we predict that a quantum spin in the junction can absorb it. Specifically, when $\omega_{\rm J}$ matches 
a spin transition frequency, Cooper-pair tunneling drives a spin coherence that rectifies the Josephson current into a dc signal, 
the \emph{Josephson spin resonance} (JSR). Each current peak has a width given by the spin coherence time $T_2$ and a height determined
by a pair-induced Rabi frequency. We derive the selection rules that decide which transitions are JSR active and discuss in which 
systems this phenomenon can be observed. Overall, JSR enables microwave-free spin resonance in superconducting scanning tunneling 
microscopy.
\end{abstract}

\maketitle

\paragraph*{Introduction.}
Electron spin resonance (ESR) combined with scanning tunneling microscopy (STM) can address and coherently control individual atomic
spins~\cite{Baumann2015,Chen2023}. It needs microwaves delivered to the tunnel junction, and that limits the bandwidth and causes heating. 
Superconducting tips and substrates have independently become a standard tool in spin spectroscopy. The superconducting gap sharpens 
the energy resolution, and it protects spin excitations from decaying into electron--hole pairs. Thus, for instance, for metal--organic 
molecules whose ligands decouple the spin from the condensate, excited spin states with energy less than $2\Dz$ ($\Dz$ being the gap) live
$T_1\approx12$~ns on Pb(111)~\cite{Heinrich2013} and up to $80$~ns on proximitized Au films on V(100)~\cite{Vaxevani2022}, while states 
above $2\Dz$ decay within $\lesssim2$~ns~\cite{Heinrich2013,Vaxevani2022}. The same experiments resolve the zero-field splittings of single 
molecules~\cite{Heinrich2013,Heinrich2015,Liu2025,Kezilebieke2019}, tune them with the tip~\cite{Heinrich2013,Heinrich2015}, 
and follow the crossover from Yu--Shiba--Rusinov (YSR) bound states to free spin excitations as the coupling to the substrate is 
reduced~\cite{Kezilebieke2019,Vaxevani2022,Shahed2022}. Inelastic spectroscopy in superconductor--superconductor (S--S) junctions is 
well understood when quasiparticles carry the current~\cite{Berggren2014,Berggren2015,Ternes2015}, and quasiparticle tunneling can even 
excite pair-breaking transitions of a Kondo-screened molecular spin~\cite{Trivini2023}. In all of these experiments, however, the spin 
is probed by quasiparticles, and the Cooper-pair channel of the junction has not been used.

A voltage-biased S--S junction also contains its own coherent drive, the ac Josephson current~\cite{Josephson1962}. It oscillates at 
the Josephson frequency $\omega_{\rm J} = 2eV/\hbar$, and the bias tunes it continuously across the whole subgap range. In previous 
theories of S--S spin spectroscopy, this pair contribution was ignored because it oscillates and was argued to vanish on
average~\cite{Berggren2015}. Yet a dc pair current at finite subgap bias is possible whenever some mechanism absorbs the energy 
$2eV$ released by each tunneling pair. In small junctions this role is played by the electromagnetic environment: in the regime of 
dynamical Coulomb blockade (DCB), routinely reached in STM, the pair energy is transferred to environmental modes and the 
supercurrent becomes a dc Cooper-pair peak at finite bias voltage~\cite{Averin1990,IngoldNazarov1992,Jack2016,Ast2016}. This raises 
the question of whether a single quantum spin can take over this role.

In this Letter we show that when $2eV = \hbar\omega_{ki}$ for a transition $|i\rangle \to |k\rangle$ of the spin, the Josephson field 
drives a spin coherence that oscillates at exactly $\omega_{\rm J}$. Its beating with the Josephson current produces a \emph{dc} 
current. The junction then works as its own microwave source and detector. We call this effect \emph{Josephson spin resonance} (JSR).
To leading order in the tunneling coupling, each JSR line inside the gap is a Lorentzian and the current has a simple form: $2e$ times 
the rate of Cooper-pair-driven spin transitions [Eq.~\eqref{eq:golden}]. The linewidth gives the decoherence time $T_2$ of each 
transition. With conventional spin-singlet superconductors, JSR obeys selection rules set only by the symmetry group of the spin 
Hamiltonian and they differ from those of ESR and inelastic tunneling spectroscopy. 

\sidecaptionvpos{figure}{c}
\begin{SCfigure*}[][t]
    \centering
    \includegraphics[width=0.66\textwidth]{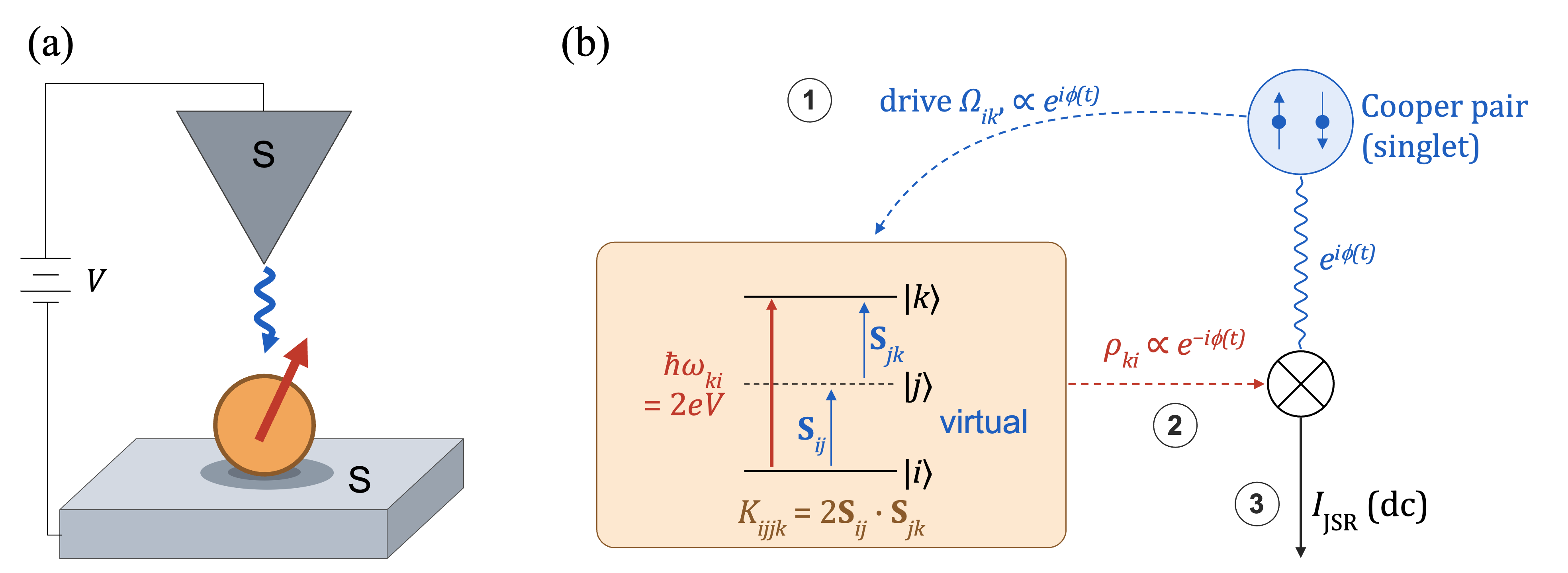}
    \centering
    \caption{\panelcaption{a} A quantum spin $\bm S$ in the tunnel barrier of a voltage-biased S--S junction.
    \panelcaption{b} Mechanism of JSR. (1)~A Cooper pair (blue) tunnels as two electrons in a singlet. Each
    electron scatters off the spin, taking it from $|i\rangle$ to $|k\rangle$ through an intermediate level $|j\rangle$,
    with amplitude $\K_{ijjk}=2\bm S_{ij}\cdot\bm S_{jk}$. Every pair transfer carries the Josephson phase factor
    $e^{i\phi(t)}$. (2)~When $\omega_{\rm J}=\omega_{ki}$, this process is a resonant drive
    with Rabi frequency $\Om_{ik}$ [Eq.~\eqref{eq:rabi}] and builds a spin coherence $\rho_{ik}\propto e^{i\phi(t)}$ that
    is locked to the Josephson phase. (3)~The same pair process reads the coherence out: the product of $e^{i\phi(t)}$
    and $\rho_{ki}\propto e^{-i\phi(t)}$ is time independent and gives the dc current $\IJSR$ [Eq.~\eqref{eq:IJSR}],
    equal to $2e$ times the rate of pair-driven spin excitations [Eq.~\eqref{eq:golden}].}
    \label{fig_1_system}
\end{SCfigure*}
%

\paragraph*{Model.}
We consider two identical spin-singlet superconducting electrodes (zero-temperature gap $\Dz$) coupled through a tunnel barrier. The 
barrier contains a quantum spin $\bm S$ with Hamiltonian $H_S$, eigenstates $|i\rangle$, energies $E_i$, and transition frequencies 
$\omega_{ij}=(E_i-E_j)/\hbar$ [Fig.~\ref{fig_1_system}(a)]. The tunneling Hamiltonian is \cite{Fernandez-Rossier2009,Ast2024}
\begin{equation}
H_T = t_{\rm hop} \,e^{i\phi(t)/2}\sum_{\sigma\sigma^{\prime}} c^\dagger_{L\sigma}\, \Lambda_{\sigma\sigma^{\prime}} \,
c_{R\sigma^{\prime}} + \mathrm{h.c.},\quad \Lambda = \mathbb 1 + \lambda\,\bm\sigma\cdot\bm S,
\label{eq:HT}
\end{equation}
where $\phi(t)=\phi_0+\omega_{\rm J} t$ is the time-dependent superconducting phase difference (with $\phi_0$ being its dc 
part), $c^\dagger_{X\sigma},c_{X\sigma}$ are creation and annihilation electron operators in electrode $X=L,R$, $t_{\rm hop}$ 
is the hopping between $L$ and $R$, which has been chosen real, and $\sigma, \sigma^\prime$ are spin indices. The parameter
$\lambda$ represents the strength of the interaction, $\bm\sigma$ are the Pauli matrices and $\bm S$ the spin operators, 
which are defined dimensionless. We denote the normal-state transmission by $\tau_0 = 4\pi^2t^2_{\rm hop} \rho_F^2\ll1$, 
where $\rho_F$ is the normal density of states at the Fermi level. For the spin Hamiltonian we take the standard form $H_S = 
DS_z^2 + E(S_x^2-S_y^2) + g\mu_B\bm B\cdot\bm S$, which we use to analyze the examples addressed below. Here, 
$D$ and $E$ are anisotropy parameters while $g$, $\mu_\mathrm{B}$ and $\bm B$ are the electron $g$-factor, the Bohr magneton 
and the magnetic field, respectively.

The model is based on three main assumptions. (i) The spin couples to the electrodes only through tunneling, so there is no 
direct exchange with the condensate. This excludes YSR states~\cite{Shiba1968,Yazdani1997,Heinrich2018}. In the case of molecules, 
this is the regime in which ligands keep the spin away from the substrate, identified experimentally by an unperturbed gap and 
spin-excitation replicas outside it~\cite{Heinrich2013,Heinrich2015,Vaxevani2022,Kezilebieke2019,Liu2025}. 
Approaching the tip too closely can switch such molecules into the YSR regime~\cite{Vaxevani2022,Kezilebieke2019}. 
(ii) The bias is ideal, with no phase diffusion from the electromagnetic environment. (iii) The levels of $H_S$ are 
non-degenerate. For half-integer spins, such as the $S=5/2$ Fe(III) porphyrins \cite{Heinrich2013, Heinrich2015}, this 
requires $B\neq0$ because of Kramers degeneracy.

All results are expressed through three dimensionless convolutions of the electrode Green's functions 
[Supplemental Material (SM) \cite{SM}, Sec.~S1]:
\begin{align}
i_N(v) &= \!\int\! du\, \mathrm{Im}g^r(u)\,\mathrm{Im}g^r(u+v)\, n_{\rm F}(u)[1{-}n_{\rm F}(u+v)], \nonumber\\
i_c(v) &= \!\int\! du\, \mathrm{Im}f^r(u)\,\mathrm{Im}f^r(u+v)\, n_{\rm F}(u)[1{-}n_{\rm F}(u+v)], \label{eq:integrals}
\end{align}
together with their principal-value partner $i_s(v)$ (Sec.~S1 \cite{SM}). Energies are in units of $\Dz$, $v=eV/\Dz$, the
electrode Green's functions are given by
\begin{equation*}
g^{r}(u)=-\frac{u+i\eta}{\sqrt{1-(u+i\eta)^2}},\quad f^{r}(u)=-\frac{1}{\sqrt{1-(u+i\eta)^2}},
\end{equation*}
with a Dynes broadening $\eta$~\cite{Dynes1978}, and $n_{\rm F}$ is the Fermi function. In the normal limit $i_N(v)-i_N(-v)\to v$. 
The combination $i_s(0)=\pi/4$ reproduces the Ambegaokar--Baratoff critical current~\cite{Ambegaokar1963}. The quantity $i_N$ 
is the usual quasiparticle convolution, while $i_c$ and $i_s$ give the cosine and sine amplitudes of the ac Josephson current
\cite{Barone1982}. 

\paragraph*{Physical picture.}
Before the formal derivation we describe the mechanism in the three steps of Fig.~\ref{fig_1_system}(b).
(1)~\emph{Spin-dependent pair tunneling.} A Cooper pair crosses the barrier as two electrons in a spin singlet. The leading 
spin-dependent pair process has both electrons scatter: the first takes the spin from $|i\rangle$ to an intermediate virtual 
level $|j\rangle$, and the second from $|j\rangle$ to $|k\rangle$. This process is determined by the amplitude 
$\K_{ijjk}=2\bm S_{ij}\cdot\bm S_{jk}$. This amplitude is rotation-invariant, which is the origin of the selection rules discussed 
below. (2)~\emph{Drive.} Each pair transfer carries the factor $e^{i\phi(t)}$, so this process acts on the spin as a coherent 
field at $\omega_{\rm J}$. When $\omega_{\rm J}=\omega_{ki}$, it builds a coherence that is locked to the Josephson phase, 
$\rho_{ik}(t)=\hat\rho_{ik} e^{i\phi(t)}$, just as a spin follows the microwave field in ESR. (3)~\emph{Detection.} The same 
process carries charge $2e$, so its contribution to the current is the product of $e^{i\phi(t)}$ and $\rho_{ki}(t)\propto 
e^{-i\phi(t)}$. The time dependence cancels and a dc current remains. The ordinary ac Josephson current lacks the second factor 
and averages to zero. The junction thus plays all three roles of an ESR setup: source, coupling, and phase-sensitive detector, 
with the Josephson phase as its own reference.

\paragraph*{Current and spin dynamics.}
We compute the current using linear-response theory with $H_T$ as perturbation and with the spin correlators evaluated in 
the nonequilibrium spin state $\rho$. Terms that are linear in $\lambda$ vanish for spin-degenerate electrodes. The current 
then splits into $I_T=I_{\rm el}+I_{\rm inel}+I_J+\IJSR$ (Sec.~S2 \cite{SM}). Here $I_{\rm el}$ is the standard elastic 
quasiparticle current and $I_J$ the ac Josephson current, both are of order $\lambda^0$. The other two terms are of order 
$\lambda^2$: the quasiparticle inelastic current~\cite{Berggren2015,Ternes2015}
\begin{equation}
I_{\rm inel} = \lambda^2\frac{e}{h}\tau_0\Dz\sum_{ij}\rho_{ii}\K_{ijji}\big[i_N(v+u_{ij})-i_N(-v+u_{ij})\big],
\end{equation}
and the pair term $\IJSR$, to be discussed below. In the previous expression we have used the definitions 
$u_{ij}=\hbar\omega_{ij}/\Dz$ and $\K_{ijkl}=2\bm S_{ij}\cdot\bm S_{kl}$ for the spin tensor.

The spin state follows from a Redfield master equation in which the tunneling electrons act as the bath~\cite{Cohen1998,Ast2024}.
The bath correlator contains three harmonics, $e^{ik\phi(t)}$ with $k=0,\pm1$. The $k=0$ part gives the quasiparticle transition 
rates $\Gamma_{i\to j}$ and the dephasing rates $\gamma_{ij}$, to which we add intrinsic rates $\Gamma^0_{i\to j}$ and 
$\gamma^0_{ij}$. The Cooper-pair parts with $k=\pm1$ enter exactly as a coherent drive at the Josephson frequency $\omega_{\rm J}$. 
In the secular approximation, a coherence $\rho_{ik}$ survives in steady state only if a transition is resonant, $\omega_{ki} \simeq
\omega_{\rm J}$. In the frame that rotates with the Josephson phase, $\hat\rho_{ik}=e^{-i\phi(t)}\rho_{ik}$ for $E_k>E_i$, the 
equations become time independent (Sec.~S3 \cite{SM}):
\begin{align}
\dot{\hat\rho}_{ik} &= -(\gamma_{ik}+i\zeta_{ki})\,\hat\rho_{ik} + \sum_n R^{(+)}_{iknn}\,\rho_{nn},\nonumber\\
\dot\rho_{aa} &= \sum_{n}\big(\Gamma_{n\to a}\rho_{nn}-\Gamma_{a\to n}\rho_{aa}\big) + 
2\,\mathrm{Re}\!\sum_{c<d}R^{(-)}_{aacd}\,\hat\rho_{cd},
\label{eq:bloch}
\end{align}
where $\zeta_{ki}=\omega_{\rm J}-\omega_{ki}$ is the detuning. The pair-induced drive terms $R^{(\pm)}$ are built from 
$\Dc(v)=i_c(v)+i\,i_s(v)$. The resonant coherence produces a dc current:
\begin{multline}
\IJSR = \lambda^2\frac{e}{h}\tau_0\Dz\sum_{k>i,\,j}\mathrm{Re}\Big\{\K_{ijjk}\,\hat\rho_{ki}\\
\times\big[\Dc(v+u_{ij})-\Dc^*(-v-u_{jk})\big]\Big\}.
\label{eq:IJSR}
\end{multline}
This expression holds for $V>0$, and $\IJSR(-V)=-\IJSR(V)$. Equation~\eqref{eq:IJSR} does not depend on $\phi_0$, so it is a true 
dc signal that survives averaging over the phase.

\begin{figure*}[t]
	\centering
	\includegraphics[width=0.8\textwidth]{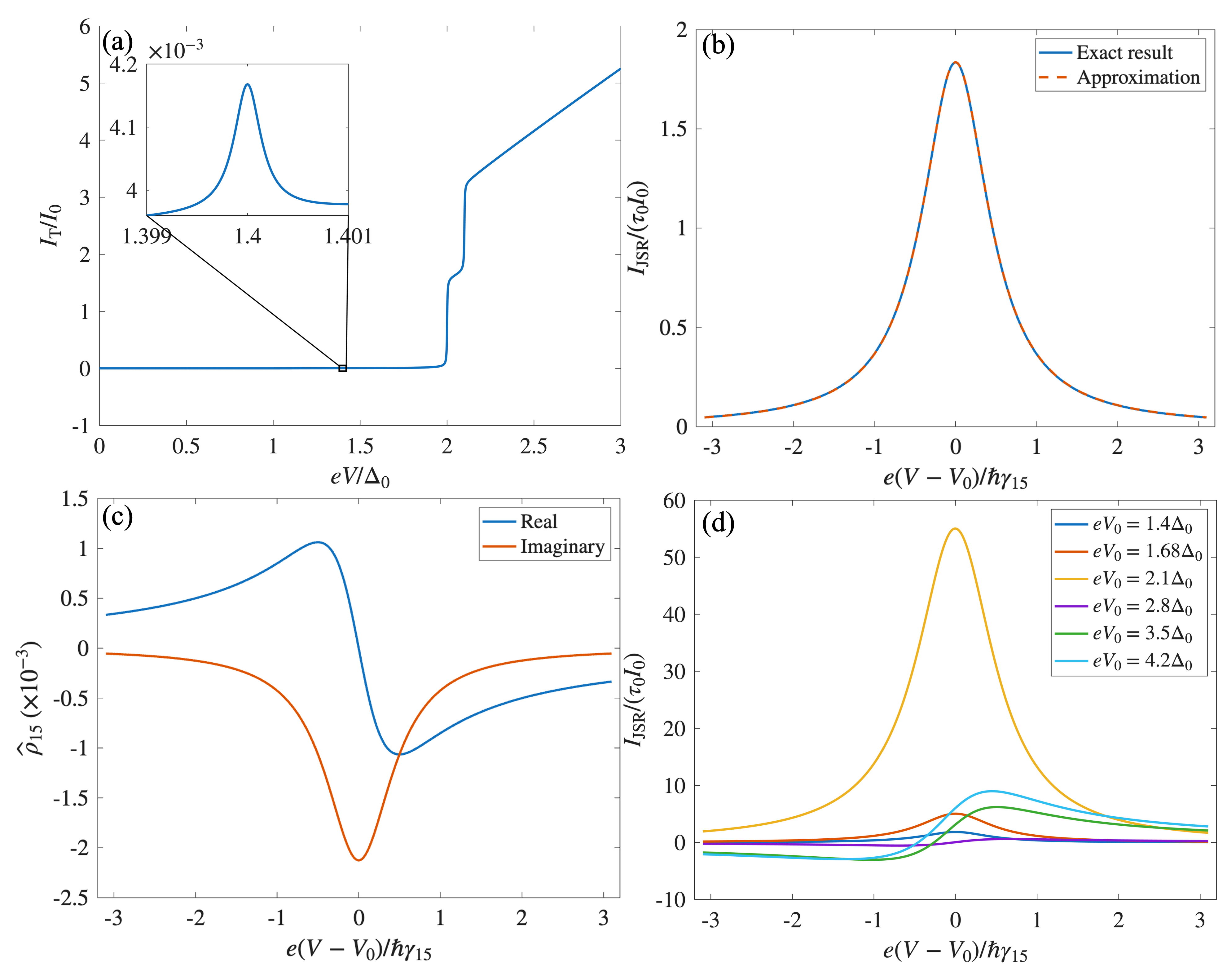}
	\centering
	\caption{Example of JSR for $S=2$. (a) Total dc current, in units of $I_0=2e\tau_0\Dz/h$, a a function of the bias voltage. 
	The signal is dominated by the quasiparticle current. The step at $eV=2\Dz+E_2-E_1=2.1\Dz$ is due to the quasiparticle excitation 
    of the spin $\ket{1}\to\ket{2}$. The inset shows the part where $\IJSR\neq0$. The parameters used were:
	$D=0.55\Dz$, $E=0.25\Dz$, $B=0$, $\tau_0=10^{-4}$, $\lambda=0.5$, $\hbar\gamma^0=\hbar\Gamma^0=10^{-4}\Dz$, $k_{\rm B}T=10^{-5}\Dz$, 
	$\eta=10^{-3}$; hence $\hbar\gamma_{15}=3\times10^{-4}\Dz$ and $eV_0=(E_5-E_1)/2=1.4\Dz$. (b) Close-up of just the $\IJSR$ term. Exact 
	result (solid) compared with Eq.~\eqref{eq:golden} (dashed). Here, $eV_0=(E_5-E_1)/2$ is the resonant voltage and $\gamma_{15}$ 
	is the dephasing rate of the active transition. (c) $\mathrm{Re}\,\hat\rho_{15}$ (dispersive) and $\mathrm{Im}\,\hat\rho_{15}$ 
	(absorptive), as in a microwave-driven ESR experiment. (d) JSR lineshape for different values of the resonant voltage $V_0$. 
	To shift $V_0$ we simply multiplied $H_S$ by a given factor. When $V_0$ is clearly greater than $2\Dz$ the $i_c$ components 
	contribute by mixing the absorptive and dispersive components of $\rho_{15}$ and breaking Eq.~\eqref{eq:golden}.}
	\label{fig:B0}
\end{figure*}

\paragraph*{Lorentzian lines and $T_2$.}
Assuming that all virtual transitions 
stay below the pair-breaking threshold, $v+u_{ij}<2$ for every intermediate $j$, the cosine terms $i_c$ drop out. Then the drive 
reduces to a Rabi frequency $\Om_{ik}$ defined as
\begin{equation}
\hbar\Om_{ik}=\frac{\lambda^2\tau_0\Dz}{4\pi}\,\mathcal M_{ik},\quad \mathcal M_{ik}=\sum_j \K_{ijjk}\, i_s(v+u_{ij}).
\label{eq:rabi}
\end{equation}
The dimensionless matrix element $\mathcal M_{ik}$ depends only on $H_S$ and on $v$. In this limit the pair terms of 
Eq.~\eqref{eq:bloch} are exactly those generated by the Hamiltonian
\begin{equation}
H_{\rm drive}(t)=\hbar\sum_{k>i}\Om_{ik}\,e^{i\phi(t)}\,|i\rangle\langle k|+{\rm h.c.} \, ,
\label{eq:Hdrive}
\end{equation}
which is the spin-dependent part of the Josephson coupling. Equation~\eqref{eq:IJSR} is then the expectation value of the
corresponding current operator,
\begin{equation}
\IJSR = \frac{2e}{\hbar} \langle \frac{\partial H_{\rm drive}}{\partial\phi} \rangle = 
4e \sum_{k>i} \mathrm{Im} \big(\Om^{\ast}_{ik}\,\hat\rho_{ik}\big).
\label{eq:bridge}
\end{equation}
Only the quadrature of the coherence that is in phase with the drive, the absorptive one, carries a dc current; the
dispersive one does not [Fig.~\ref{fig:B0}(c)]. Since the spin energy changes at the rate
$\langle\partial H_{\rm drive}/\partial t\rangle=\omega_{\rm J}\langle\partial H_{\rm drive}/\partial\phi\rangle=\IJSR V$,
Eq.~\eqref{eq:bridge} expresses energy conservation: each pair-driven excitation $|i\rangle\to|k\rangle$ absorbs
$\hbar\omega_{ki}=2eV$ and transfers one Cooper pair downhill. In this limit, the steady state of 
Eq.~\eqref{eq:bloch} is $\hat\rho_{ik}=i\Om_{ik}(\rho_{ii}-\rho_{kk})/(\gamma_{ik}+i\zeta_{ki})$. Substituting it into 
Eq.~\eqref{eq:IJSR} gives
\begin{equation}
\IJSR \simeq 2e\sum_{k>i}\frac{2|\Om_{ik}|^2\,\gamma_{ik}}{\gamma_{ik}^2+(\omega_J-\omega_{ki})^2}\,\big(\rho_{ii}-\rho_{kk}\big).
\label{eq:golden}
\end{equation}
Equation~\eqref{eq:golden} is thus $2e$ times the net golden-rule rate of transitions induced by the Josephson drive. 
The sign is fixed by the population difference. JSR can thus be viewed as the counterpart of 
inelastic Cooper-pair tunneling in DCB, in which the energy $2eV$ is absorbed by a single spin rather than by the 
electromagnetic environment. The origin of the irreversibility is, however, different: in DCB the phase itself 
fluctuates, whereas in JSR it evolves coherently, the spin coherence is locked to it, and the irreversibility comes 
only from the spin decoherence rate $\gamma_{ik}$.

Each JSR line is therefore a Lorentzian centered at $2eV=\hbar\omega_{ki}$. Its full width at half maximum, in $eV$, is 
$\hbar\gamma_{ik}$, which gives $T_2^{(ik)}=1/\gamma_{ik}$ separately for each transition. Its area,
\begin{equation}
\int\! dV\,\IJSR = 2\pi\hbar\,|\Om_{ik}|^2(\rho_{ii}-\rho_{kk}),
\label{eq:area}
\end{equation}
is independent of $\gamma_{ik}$ and gives the pair-induced Rabi frequency $|\Om_{ik}|$. This means in practice that $T_2$ can 
be read from the width only if the voltage resolution is better than $\hbar\gamma_{ik}/e$, but Eq.~\eqref{eq:area} holds 
for any additional broadening by bias noise or the electromagnetic environment.

Equation~\eqref{eq:area} assumes weak drive, $|\Om_{ik}|^2/(\gamma_{ik}\Gamma_{1})\ll1$, where $\Gamma_1$ is the population 
relaxation rate. Otherwise the occupations, which are voltage dependent, vary significantly in a scale $\gamma_{ik}$ and 
modify the Lorentzian shape of the peak, as well as its area. We have also neglected the pair-induced level shift, the 
imaginary part of the Redfield tensor. That shift moves the resonance by an amount of order $\lambda^2\tau_0\Dz$ and is 
the nonequilibrium counterpart of the Cooper-pair-induced anisotropy of Ref.~\cite{Berggren2015}.

It is worth mentioning that to verify the main result for $\IJSR$, we have computed it in alternative 
way using a fourth-order perturbation theory in $H_T$ (order $\tau^2_0$), with thermal populations (Sec.~S5 ~\cite{SM}). 
Such a calculation exactly reproduces Eq.~\eqref{eq:IJSR} once a convergence factor is introduced, and that factor is 
identified with $\gamma_{ik}$.

\paragraph*{Selection rules.}
The drive \eqref{eq:rabi} is a matrix element, $\Om_{ik}\propto\langle i|\hat{\mathcal T}|k\rangle$, of the operator
$\hat{\mathcal T}=2\sum_{a}S^a\,\mathcal P\,S^a$, where $\mathcal P=\sum_j i_s(v+u_{ij})\,|j\rangle\langle j|$ and $a={x,y,z}$. 
This operator is a scalar under spin rotations, as expected for the exchange of a spin-singlet Cooper pair. It therefore 
commutes with the representation $U(g)$ of every element $g$ of the symmetry group $G$ of $H_S$. For non-degenerate 
levels, $U(g)|i\rangle=\chi_i(g)|i\rangle$ with $|\chi_i|=1$, where $\chi_i(g)$ is the character of the irreducible 
representation appearing on the subspace $\ket{i}$ in the reducible representation $U(g)$. This gives
\begin{equation}
\Om_{ik}\neq0\ \Rightarrow\ \chi_i(g)=\chi_k(g)\quad\forall g\in G.
\label{eq:selection}
\end{equation}
Pair-driven transitions therefore connect only levels that belong to the same one-dimensional irreducible representation. 
If $[H_S,S_z]=0$, the symmetry operators are the rotations along the $z$ axis $e^{-i\varphi S^z}$ with characters 
$e^{-i\varphi m_i}$, where $m_i$ is the angular momentum along the $z$ axis of the state $\ket{i}$. Then Eq.~\eqref{eq:selection} 
forces $m_i=m_k$, and hence $\ket{i} = \ket{k}$, so there is no JSR. The physical reason is that a Cooper pair carries 
no angular momentum and cannot change $m$. Quasiparticle spin excitations obey a different rule: they allow 
$\Delta m=0,\pm1$~\cite{Berggren2015}. A spin-$1/2$ always has a symmetry axis, so it is JSR-silent. The minimal JSR-active 
system is $S=1$ with $D\neq0$ and a field that is neither parallel nor perpendicular to the anisotropy axis. In that case 
all three transitions are allowed.

\begin{table}[b]
\begin{ruledtabular}
\begin{tabular}{lccccc}
 & $|1\rangle$ & $|2\rangle$ & $|3\rangle$ & $|4\rangle$ & $|5\rangle$\\ \hline
$E_n$ & $-0.30$ & $-0.20$ & $1.30$ & $2.20$ & $2.50$\\
$\chi(U_z),\chi(R_x)$ & $+,+$ & $-,-$ & $-,+$ & $+,-$ & $+,+$\\
\end{tabular}
\end{ruledtabular}
\caption{Levels of $H_S$ for $S=2$, $D=0.55\Dz$, $E=0.25\Dz$, $B=0$. Energies in units of $\Dz
$, with the characters of $U_z=e^{-i\pi S_z}$ and $R_x=e^{-i\pi S_x}$.\label{tab:irreps}}
\end{table}

\paragraph*{Example: $S=2$.}
We illustrate JSR for $S=2$ with $D=0.55\Dz$ and $E=0.25\Dz$ (parameters in the caption Fig.~\ref{fig:B0}). At $B=0$, the 
symmetry group of $H_S$ is generated by the three $\pi$ rotations $e^{-i\pi S_{x,y,z}}$. The five levels fall into 
one-dimensional irreducible representations, labeled by the characters $(\chi_{U_z},\chi_{R_x})$ (Table~\ref{tab:irreps}). 
Only $|1\rangle$ and $|5\rangle$ share a representation. Accordingly, Fig.~\ref{fig:B0}(a) shows a single JSR line, 
at $eV=1.4\Dz$, deep inside the gap where the quasiparticle current vanishes. Equation~\eqref{eq:golden} reproduces the 
full Redfield solution [Fig.~\ref{fig:B0}(b)]. The coherence $\hat\rho_{15}$ has the dispersive and absorptive line shapes 
of a driven two-level system [Fig.~\ref{fig:B0}(c)]. As the position of the peak ($2eV_0=E_5-E_1$) is moved outside the gap, 
the $i_c$ terms start giving an asymmetric contribution, which breaks the approximation Eq.~\eqref{eq:golden} [Fig.~\ref{fig:B0}(d)].
We note that JSR selection rules are different from those of ESR or inelastic quasiparticle spectroscopy \cite{Fernandez-Rossier2009}, 
and in this example the transition $|1\rangle \rightarrow |5\rangle$ does not show up in the quasiparticle current (Sec.~S6 \cite{SM}).

A magnetic field removes symmetries and switches on further lines. For $\bm B\parallel\hat z$, only 
$U_z=e^{-i\pi S_z}$ survives. Since only the ground state is populated, the lines $|1\rangle\to|4\rangle$ and 
$|1\rangle\to|5\rangle$ appear. For a field tilted by $60^\circ$ in the $xz$ plane, no symmetry is left, and every transition 
out of the ground state is visible. In all cases the line positions follow the spin spectrum, the line widths give $T_2$, and 
the set of lines that appear reveals the symmetry of $H_S$. Obviously, the applied magnetic field must not exceed the critical 
field of the superconducting electrodes.

\paragraph*{Relation to experiments.} Superconducting-tip STM has already resolved the zero-field splittings of single spins 
on superconductors \cite{Heinrich2013, Vaxevani2022, Heinrich2015, Liu2025, Kezilebieke2019}, but no JSR has been reported. 
These experiments measure $dI/dV$ at the quasiparticle onsets $|eV|=2\Dz+\hbar\omega_{ki}$, whereas JSR lines would appear 
in the dc current well inside the gap, at $eV=\hbar\omega_{ki}/2$. Moreover, $\IJSR$ scales as $\tau^2_0$, whereas the quasiparticle 
signals scale as $\tau_0$, and the lock-in modulation used (tens of~$\mu$V) is much larger than the intrinsic linewidth $\hbar\gamma/e$. 
The selection rule explains why most of these systems are silent anyway. The $S=5/2$ porphyrins Fe-OEP-Cl on Pb(111) 
\cite{Heinrich2013, Heinrich2015} and FeTPP-Cl on Au/V(100) \cite{Vaxevani2022} were studied at $B=0$, where every level is 
a Kramers doublet and the spectra are described by an axial $D$ term alone ($E=0$), so $S_z$ is conserved and $\IJSR=0$. 
For $S=1$ Fe-OEP \cite{Heinrich2015} and FePc on NbSe$_2$ \cite{Kezilebieke2019} each level belongs to a different irrep at 
$B=0$, so all transitions are forbidden. The best present candidate is the rhombic Fe(II) in Fe--PTO chains on Pb(111) 
\cite{Liu2025}: it has $S=2$ and the same symmetry structure as the case in Fig.~\ref{fig:B0} (non-degenerate levels, with 
the ground state and the highest level in the same irrep), so one transition is allowed, at $eV\approx1$~mV inside the gap. 
A magnetic field in a symmetry-breaking direction makes the transitions symmetry-allowed in all these systems, 
although in Fe-OEP and FePc they remain above $2\Delta_0$. On Pb, however, the field must stay below 
$\approx80$~mT, i.e., $g\mu_BB\lesssim0.007\Dz$, so the field-induced lines might be somewhat weak. On Pb the symmetry 
must therefore be broken at $B=0$ by a finite $E$, as in Fe--PTO, while strong field-tuned JSR may require a type~II superconductor.

\paragraph*{Conclusions.}
The ac Josephson effect provides a built-in coherent drive whose frequency is tuned by the bias. A quantum spin in a 
superconducting tunnel junction rectifies it into a dc Josephson spin resonance current. The JSR lines are Lorentzians 
that directly measure $T_2$ and pair-induced Rabi frequencies, and their presence or absence is set by the symmetry of 
the spin Hamiltonian. Integer-spin molecules with rhombic anisotropy on hard-gap superconductors, such as Fe(II)--PTO 
on Pb(111) \cite{Liu2025} are natural candidates. This makes all-electrical, microwave-free spin resonance possible with
superconducting STM, and it can give access to transitions that inelastic quasiparticle spectroscopy cannot see.

We thank the Spanish Ministry of Science, Innovation, and Universities for financial support through Grant
No.\ PID2024-157536NB-C22 and the Mar\'{\i}a de Maeztu Programme for Units of Excellence in R\&D (CEX2023-001316-M).
The authors take full responsibility for the work, which benefited from AI assistance in the text of the manuscript from
Anthropic Claude Opus 5.5.

\bibliography{references}

\end{document}